\documentclass[final,5p,times,twocolumn]{elsarticle}
\biboptions{sort&compress}

\usepackage{amsmath,amssymb}
\usepackage{graphicx}
\usepackage{booktabs}
\usepackage{xcolor}
\usepackage[colorlinks=true,linkcolor=blue,citecolor=blue,urlcolor=blue]{hyperref}

\journal{Physics Letters B}

\newcommand{\sNN}{\sqrt{s_{NN}}}
\newcommand{\kms}{\kappa\sigma^2}
\newcommand{\Et}{E_t}
\newcommand{\rp}{r_p}
\newcommand{\omB}{\omega[\bar{B}]}

\begin{document}

\begin{frontmatter}

\title{Bayesian constraints on baryon stopping and quark deconfinement from net-proton fluctuations}

\author[irlnpa]{Oleh Savchuk\corref{cor1}}
\ead{savchuk@frib.msu.edu}
\cortext[cor1]{Corresponding author}
\affiliation[irlnpa]{organization={International Research Laboratory on Nuclear Physics and Astrophysics, Michigan State University and CNRS},
            city={East Lansing},
            state={MI},
            postcode={48824},
            country={USA}}

\author[harvard]{Oleksandr Stashko}
\ead{alexander.stashko@gmail.com}
\affiliation[harvard]{organization={Harvard University},
            city={Cambridge},
            state={MA},
            postcode={02138},
            country={USA}}

\begin{abstract}
Net-proton cumulant ratios measured in the RHIC Beam Energy Scan are widely studied as probes of the QCD critical point.
Here we quantify how much of their collision-energy dependence arises from the initial stopping of baryon number and whether the data constrain a crossover from baryon stopping to quark stopping near the onset of deconfinement.
The crossover energy $\Et$, crossover width $w$, hadron mobility $a_{11}$, local baryon-pair conservation strength $\rp$, and pair scaled variance $\omB$ are inferred simultaneously from the scaled variance $\omega$, skewness $S\sigma$, and kurtosis $\kms$ of 0--5\% central Au+Au collisions ($\sNN=7.7$--$200$\,GeV) reported by the STAR Collaboration.
Pure baryon stopping is strongly disfavored.
By contrast, the five-parameter crossover model and the three-parameter model of quark stopping with recombination across the full scan have nearly equal Bayesian evidence, with a log Bayes factor $\ln B=+0.3$ under independent uncertainties. Incorporating statistical correlations among the cumulant ratios via a new model-closed multinomial covariance method yields $\ln B=-0.4$.
If a crossover occurs within the scan, it is restricted to low collision energies, $\Et=9.7^{+1.3}_{-1.2}$\,GeV, well below the $14$--$20$\,GeV range previously assumed.
The data also tightly constrain the hadron mobility to $a_{11}=0.58\pm0.02$ and favor sub-Poissonian pair-multiplicity fluctuations, $\omB=0.50^{+0.21}_{-0.22}$, consistent with canonical expectations for both hadronic and quark degrees of freedom.
\end{abstract}


\end{frontmatter}

%% ------------------------------------------------------------------
\section{Introduction}
\label{sec:intro}

Event-by-event fluctuations of conserved charges have been extensively studied as probes of the equation of state of strongly interacting matter and in connection with experimental searches for the QCD critical point~\cite{Stephanov1999,Stephanov2009,Stephanov2011,BzdakReview2020}.
Measurements of net-proton cumulants $\kappa_n$ by the STAR Collaboration at RHIC~\cite{STAR2021,STAR2025,STAR2026} demonstrate a suppression of the fourth-order cumulant ratio $\kms=\kappa_4/\kappa_2$ at intermediate collision energies relative to an ideal hadron resonance gas with exact baryon number conservation. This observation has motivated the study of non-critical baselines, including exact baryon conservation, repulsive interactions, volume fluctuations, baryon-antibaryon annihilation, and hadronic transport~\cite{Begun2004,Bzdak2017,Bzdak2018,Vovchenko2020,BMRS2021,Sorensen2021,Savchuk2021,Savchuk2023}.

In the presence of isospin randomization, net-proton fluctuations are related to net-baryon fluctuations through binomial sampling~\cite{KA2012a,KA2012b}. Two distinct processes contribute to baryon-number fluctuations: the stopping of incoming nucleons toward midrapidity, which dominates at low $\sNN$, and the production of baryon-antibaryon ($B\bar B$) pairs, which dominates at the highest RHIC energies and is sensitive to local charge conservation because charges within a pair cannot fully separate over the timescale of the collision~\cite{PrattSteinhorst2020,SavchukPratt2024}.
As shown by one of the authors in Ref.~\cite{Savchuk2025}, stopping at the quark level suppresses the $n$th-order cumulant of the stopped baryon number by a factor of $3^{n-1}$ relative to baryon-level stopping.
Although quark recombination and subsequent diffusion in the hadronic phase reduce this suppression, its effect remains appreciable for higher-order cumulants. A transition from baryon to quark stopping may therefore account for the observed suppression of $\kms$ at intermediate collision energies.

In that earlier study, several parameters were fixed on the basis of general physical expectations; here we infer all model parameters systematically from the data to draw quantitative conclusions. A key parameter is the hadron mobility, which controls the equilibration of baryons formed after recombination and governs how much of the quark-stopping signal is washed out. Because this coefficient depends on the hadronization time, the duration of the subsequent hadronic evolution, and hadronic diffusion and scattering, it is difficult to predict theoretically. Equally important are the strength of local charge conservation and the variance of the produced pair multiplicity.
For an ideal gas in the canonical ensemble, the scaled variance of the antibaryon multiplicity is proportional to that of produced pairs and approaches $\omB\to 1/2$ in the limit of large pair multiplicities at fixed net baryon number~\cite{Begun2004,BMRS2021}. Deviations from the Poisson value $\omB=1$ may also arise from baryon-antibaryon annihilation~\cite{Savchuk2021} and volume fluctuations, whereas values below $1/2$ are linked to quark degrees of freedom.

To test whether the experimental data favor a transition from baryon to quark stopping, we employ Bayesian inference, which has been widely used in heavy-ion phenomenology to constrain transport coefficients, the equation of state of dense matter, and the location of the QCD critical point~\cite{Pratt2015,Bernhard2019,Oliinychenko2023,Hippert2024,Jahan2024,Jahan2026,PrattSavchuk2026}. Specifically, we treat the crossover energy $\Et$, crossover width $w$, hadron mobility $a_{11}$, local conservation strength $\rp$, and pair scaled variance $\omB$ as free parameters.

The paper is organized as follows. In Sec.~\ref{sec:model}, we formulate the model. In Sec.~\ref{sec:bayes}, we present the Bayesian analysis of the STAR net-proton cumulant ratios in 0--5\% central Au+Au collisions at $\sNN=7.7$--$200$\,GeV and introduce a self-consistent method to reconstruct the missing cross-observable covariance matrices from the model and the reported uncertainties. In Sec.~\ref{sec:results}, we present the inferred parameter constraints, examine the impact of observable correlations, and compare the Bayesian evidence across the stopping scenarios. In Sec.~\ref{sec:conc}, we discuss our conclusions.
%% ------------------------------------------------------------------
\section{Model formulation}
\label{sec:model}

We assume that the contributions to net-proton fluctuations from stopping and $B\bar{B}$ pair production are independent, so that $\kappa_n=\kappa_n^{\rm stop}+\kappa_n^{\rm pair}$. We also assume binomial isospin randomization with a proton fraction $q=0.4$ following Refs.~\cite{KA2012a,KA2012b,Savchuk2025}.

\paragraph{Baryon stopping} We fix the total stopped baryon number at $B_s=338$, equal to the mean number of participating nucleons in 0--5\% central Au+Au collisions. Each baryon enters the experimental acceptance independently with probability $\alpha_B$. Accounting for binomial isospin randomization, the probability of observing a stopped baryon as a proton within the acceptance is $\alpha_s=q\alpha_B=\langle p-\bar p\rangle/B_s$, and the resulting net-proton cumulants take the binomial form
\begin{align}
\kappa_1^{\rm B}&=\alpha_s B_s,\qquad \kappa_2^{\rm B}=B_s\alpha_s(1-\alpha_s),\nonumber\\
\kappa_3^{\rm B}&=B_s\alpha_s(1-\alpha_s)(1-2\alpha_s),\nonumber\\
\kappa_4^{\rm B}&=B_s\alpha_s(1-\alpha_s)\left[1-6\alpha_s(1-\alpha_s)\right].
\label{eq:baryon}
\end{align}

\paragraph{Quark stopping and recombination}
At the quark-stopping stage, $3B_s$ quarks are distributed independently between two rapidity windows---the experimental acceptance (window~1) and the rest of phase space (window~2)---with probabilities $\alpha_B=\alpha_s/q$ and $1-\alpha_B$, respectively.
Assuming local recombination, the baryon numbers $b_1$ and $b_2$ formed in the two windows equal one third of the corresponding quark multiplicities, conserving $b_1+b_2=B_s$.

During the subsequent hadronic stage, baryons lose memory of their initial momenta through interactions with the surrounding medium, diffusing into or out of the experimental acceptance window. Denoting by $a_{ij}$ the probability that a baryon initially in window~$i$ is found in window~$j$ at freeze-out, stationarity of the mean baryon number in each window requires $a_{21}=a_{12}\alpha_B/(1-\alpha_B)$, with $a_{12}=1-a_{11}$.
We consider $a_{11}\in[\alpha_B,1]$, spanning between complete binomial equilibration ($a_{11}=\alpha_B$, where baryons become fully decorrelated from their initial window) and zero hadronic diffusion ($a_{11}=1$).

Introducing the Bernoulli cumulant generating function (CGF) $\phi(k|a)=\ln(1-a+a\,e^k)$ and defining $u(k)=\phi(k|a_{11})-\phi(k|a_{21})$, the CGF of the baryon number in window~1 after diffusion is~\cite{Savchuk2025}
\begin{equation}
K_B^{\rm Q}(k)=B_s\,\phi(k|a_{21})+3B_s\,\phi\!\left(\tfrac{1}{3}u(k)\,\Big|\,\alpha_B\right).
\label{eq:quark}
\end{equation}
Under binomial isospin randomization, the corresponding proton CGF is $K^{\rm Q}(k)=K_B^{\rm Q}\!\big(\phi(k|q)\big)$.
At $a_{11}=\alpha_B$, $u(k)=0$ and the proton cumulants reduce to Eq.~\eqref{eq:baryon}; at $a_{11}=1$, Eq.~\eqref{eq:quark} simplifies to $K_B^{\rm Q}(k)=3B_s\,\phi(k/3|\alpha_B)$, recovering the $3^{n-1}$ suppression of the $n$th-order baryon cumulant prior to isospin randomization.
Expanding $K^{\rm Q}(k)$ about $k=0$ yields $\kappa_n^{\rm Q}$ in agreement with the analytical expressions to within $10^{-15}$.

\paragraph{Pair production, pair variance, and local conservation}
The production of $B\bar B$ pairs leaves the total net baryon number unchanged; a pair contributes to net-proton fluctuations only if one member falls inside the acceptance and the other does not. When pairs are produced independently of the stopped charge, symmetry between the baryon and antibaryon contributions causes all odd-order pair cumulants to cancel.
Let $\bar B$ denote the total produced pair (antibaryon) multiplicity per event (for quark pairs this count is three times higher), with CGF $K_{\bar B}(t)=\sum_{m\ge 1}\kappa_m[\bar B]\,t^m/m!$, mean $\langle\bar B\rangle=\langle\bar p\rangle/\alpha_p$, and scaled variance $\omB=\kappa_2[\bar B]/\langle\bar B\rangle\ge 0$, where $\alpha_p$ is the effective proton or antiproton acceptance per pair member and $\langle\bar p\rangle$ is the mean antiproton multiplicity in the acceptance.

For independent binomial acceptance of the pair members, the pair CGF takes the form $K^{\rm pair}(k)=K_{\bar B}\!\big(\phi(k|\alpha_p)+\phi(-k|\alpha_p)\big)$.
Because $\phi(k|\alpha_p)+\phi(-k|\alpha_p)=\alpha_p(1-\alpha_p)k^2+\mathcal{O}(k^4)$ is even in $k$, all odd pair cumulants vanish ($\kappa_{2m-1}^{\rm pair}=0$), while the second- and fourth-order cumulants are~\cite{Savchuk2025}
\begin{align}
\kappa_2^{\rm pair}&=2\langle\bar p\rangle(1-\alpha_p),\nonumber\\
\kappa_4^{\rm pair}&=2\langle\bar p\rangle(1-\alpha_p)\Big[1+6\alpha_p(1-\alpha_p)\big(\omB-1\big)\Big].
\label{eq:pairs}
\end{align}
At fixed $\alpha_p$ and $\langle\bar p\rangle$, only the fourth-order cumulant in Eq.~\eqref{eq:pairs} depends on $\omB$; higher-order pair cumulants $\kappa_{m\ge 3}[\bar B]$ enter the net-proton cumulants at sixth and higher orders.

For a Poisson pair-multiplicity distribution, $\omB=1$. For an ideal gas with exact baryon conservation, $B-\bar B=B_s$, the pair multiplicity follows a Bessel distribution~\cite{Begun2004,BMRS2021}, with $\omB$ decreasing from unity at $\langle\bar B\rangle\ll B_s$ to $1/2$ at $\langle\bar B\rangle\gg B_s$. Baryon-antibaryon annihilation also produces sub-Poissonian fluctuations~\cite{Savchuk2021}, whereas volume and cluster fluctuations can yield $\omB>1$. In contrast to Ref.~\cite{Savchuk2025}, here we treat $\omB$ as a collision-energy-independent free parameter.

Local baryon conservation is modeled phenomenologically by setting $\alpha_p=\rp\alpha_s$ with $\rp\ge 1$. Values $\rp>1$ reflect that pairs created close in rapidity are co-accepted more frequently than stopped nucleons, suppressing net-charge fluctuations. For $\rp=1$ ($\alpha_p=\alpha_s$), Eqs.~\eqref{eq:baryon} and~\eqref{eq:pairs} reproduce the exact global-conservation identity $\kms=1+3\alpha_s(1-\alpha_s)(\omega[B+\bar B]-2)$ for arbitrary $\omB$~\cite{BMRS2021,Savchuk2025}.

\paragraph{Crossover}
We model a smooth transition from baryon to quark stopping by interpolating between the stopped cumulants,
\begin{equation}
\label{eq:mix}
\kappa_n^{\rm stop}(\sNN)=[1-f_q(\sNN)]\,\kappa_n^{\rm B}+f_q(\sNN)\,\kappa_n^{\rm Q},
\end{equation}
with
\begin{equation}
\label{eq:cross}
f_q(\sNN)=\left[1+\exp\!\left(-\frac{\ln\sNN-\ln\Et}{w}\right)\right]^{-1},
\end{equation}
where $\Et$ and $w$ denote the midpoint and logarithmic width of the crossover, respectively.
Equation~\eqref{eq:mix} describes an independent-source mixture within each collision rather than an event-by-event superposition of distinct collision classes, which would induce large mixing terms in higher-order cumulants~\cite{Bzdak2018}. Pair production occurs after the initial stopping stage and is not assigned an explicit change of degrees of freedom, although the created pairs themselves may be either hadronic or partonic in origin.

%% ------------------------------------------------------------------
\section{Data and Bayesian Inference}
\label{sec:bayes}

\subsection{Experimental inputs, priors, and likelihood}
\label{sec:data}

\begin{table}[t]
\centering
\footnotesize
\setlength{\tabcolsep}{3.4pt}
\caption{STAR 0--5\% central Au+Au inputs ($|y|<0.5$, $0.4<p_T<2.0$\,GeV/$c$) compiled from Refs.~\cite{STAR2021,STAR2025} and their accompanying HEPData tables. Uncertainties on $\omega$, $S\sigma$, and $\kms$ combine the published statistical and systematic errors in quadrature prior to adding the baseline $\epsilon=2\%$ relative uncertainty on $\omega$ and $S\sigma$ (see text).}
\label{tab:data}
\begin{tabular}{rccccc}
\toprule
$\sNN$ & $\langle p-\bar p\rangle$ & $\langle\bar p\rangle$ & $\omega$ & $S\sigma$ & $\kms$\\
(GeV) & & & & & \\
\midrule
7.7  & 41.21 &  0.23 & $0.887\pm0.003$ & $0.748\pm0.021$ & $0.42\pm0.28$\\
9.2  & 36.70 &  0.46 & $0.897\pm0.004$ & $0.754\pm0.017$ & $0.55\pm0.19$\\
11.5 & 32.32 &  0.93 & $0.916\pm0.004$ & $0.718\pm0.015$ & $0.38\pm0.15$\\
14.6 & 27.77 &  1.62 & $0.972\pm0.005$ & $0.679\pm0.012$ & $0.43\pm0.11$\\
17.3 & 24.60 &  2.18 & $1.033\pm0.005$ & $0.653\pm0.014$ & $0.36\pm0.14$\\
19.6 & 22.82 &  2.72 & $1.089\pm0.005$ & $0.625\pm0.010$ & $0.33\pm0.08$\\
27   & 18.85 &  4.24 & $1.290\pm0.009$ & $0.543\pm0.014$ & $0.60\pm0.10$\\
39   & 13.47 &  5.67 & $1.674\pm0.009$ & $0.441\pm0.017$ & $0.74\pm0.21$\\
54.4 & 11.11 &  7.58 & $2.142\pm0.019$ & $0.350\pm0.012$ & $0.70\pm0.07$\\
62.4 & 10.10 &  8.01 & $2.352\pm0.013$ & $0.327\pm0.024$ & $0.79\pm0.28$\\
200  &  4.57 & 14.26 & $6.612\pm0.037$ & $0.123\pm0.016$ & $0.90\pm0.25$\\
\bottomrule
\end{tabular}
\end{table}

We analyze the STAR measurements of net-proton cumulants in 0--5\% central Au+Au collisions at 11 beam energies spanning $\sNN=7.7$--$200$\,GeV within $|y|<0.5$ and $0.4<p_T<2.0$\,GeV/$c$~\cite{STAR2021,STAR2025}.
The dataset combines the BES-II measurements at $\sNN=7.7$--$27$\,GeV ~\cite{STAR2025} with the BES-I measurements at $\sNN=39$--$200$\,GeV, including the erratum at $54.4$\,GeV~\cite{STAR2021}.
For BES-II energies, the mean net-proton multiplicity $\langle p-\bar p\rangle=C_1$ is taken from the Ref.~\cite{STAR2025}, while $\langle\bar p\rangle$ is determined from $C_1$, $C_2$, and $C_2/\langle p+\bar p\rangle$. For BES-I energies, the corresponding mean multiplicities are taken from the  Ref.~\cite{STAR2021}. From the cumulant ratios $C_2/\langle p+\bar p\rangle$, $C_3/C_1$, and $C_4/C_2$ compiled in Ref.~\cite{STAR2025}, we obtain
\begin{equation}
\omega=
\frac{C_2}{\langle p+\bar p\rangle}
\frac{\langle p-\bar p\rangle+2\langle\bar p\rangle}
{\langle p-\bar p\rangle},
\qquad
S\sigma=\frac{C_3/C_1}{\omega},
\end{equation}
while $\kms=C_4/C_2$; the resulting inputs are listed in Table~\ref{tab:data}.

Because tracking-efficiency systematics largely cancel in $C_2/\langle p+\bar p\rangle$, its reported relative uncertainty is only $0.4$--$0.9\%$ and omits the uncertainty of the conversion factor $\langle p+\bar p\rangle/\langle p-\bar p\rangle$ (for comparison, the relative uncertainties of $C_2/C_1$ reported directly in BES-I at $\sNN=62.4$--$200$\,GeV are $1.4$--$1.8\%$~\cite{STAR2021}).
Fitting the crossover model to the 33 data points with the bare uncertainties in Table~\ref{tab:data} yields $\chi^2_{\min}=103.0$, dominated by sub-percent residuals in $\omega$.
To account for both the conversion-factor uncertainty and the simplifying approximations of the model, we add a relative uncertainty $\epsilon$ in quadrature to $\omega$ and $S\sigma$. We adopt $\epsilon=2\%$ as our baseline and test the sensitivity to $\epsilon$ in Sec.~\ref{sec:results}.

\begin{table}[t]
\centering
\footnotesize
\setlength{\tabcolsep}{4pt}
\caption{Model parameters and priors on the domain $\Et\in[7.7,200]$\,GeV, $w\in[0.05,1]$, $a_{11}\in[0.3048,1]$ (bounded below by $\alpha_B$ at $7.7$\,GeV), $\rp\in[1,5]$, and $\omB\in[0,2]$.}
\label{tab:priors}
\begin{tabular}{lll}
\toprule
Parameter & Flat prior & Informed prior\\
\midrule
$\Et$ (GeV) & uniform in $\ln\Et$ & $\mathcal{N}(\ln 17,\,0.2^2)$ in $\ln\Et$\\
$w$ & uniform & half-normal, scale $0.15$\\
$a_{11}$ & uniform & $\mathcal{N}(0.75,\,0.10^2)$\\
$\rp=\alpha_p/\alpha_s$ & uniform & half-normal ($>1$), scale $0.5$\\
$\omB$ & uniform & $\mathcal{N}(1.0,\,0.25^2)$\\
\bottomrule
\end{tabular}
\end{table}

The full parameter vector is $\theta=(\ln\Et,w,a_{11},\rp,\omB)$, with $\langle p-\bar p\rangle$ and $\langle\bar p\rangle$ fixed to Table~\ref{tab:data}. We consider two sets of priors specified in 
Table~\ref{tab:priors} on the five-dimensional domain: a default uninformative (flat) prior, where $\omB\in[0,2]$ spans symmetrically around the Poisson value from deterministic pairs ($\omB=0$) to twice-Poissonian fluctuations ($\omB=2$), and an informed prior centered on the baseline assumptions of Ref.~\cite{Savchuk2025} ($\Et\approx 17$\,GeV, $a_{11}=0.75$, $\rp$ near $1$, and Poisson pair variance $\omB\approx1$).

Neglecting correlations between the measured cumulant ratios, we write the Gaussian log-likelihood, up to an additive constant, as
\begin{equation}
\ln L(\theta)=-\frac{1}{2}\sum_{o\in\{\omega,S\sigma,\kms\}}\lambda_o\sum_{i=1}^{11}\frac{\big[d_{oi}-m_{oi}(\theta)\big]^2}{\sigma_{oi}^2},
\label{eq:like}
\end{equation}
where $d_{oi}$ and $m_{oi}(\theta)$ are the experimental and model values of the observable $o$ at the $i$th collision energy, respectively, and $\sigma_{oi}$ is the corresponding uncertainty.
We set $\lambda_\omega=\lambda_{S\sigma}=1$ and $\lambda_{\kms}=\lambda$. Unless otherwise specified, $\lambda=1$. We also consider $\lambda\in[0.5,4]$ to examine the sensitivity of the inferred parameters to the weight assigned to $\kms$ in the likelihood.

The posterior distribution $P(\theta|d)\propto L(\theta)\pi(\theta)$ is sampled with an affine-invariant ensemble sampler~\cite{GW2010} using $100$ walkers and $8\times10^4$ post-burn-in steps per walker following a $2\times10^4$-step burn-in.
Integrated autocorrelation times are $\tau\approx 60$--$140$ steps, with split $\hat R\le 1.002$ across all runs.

For Bayesian model comparison, we evaluate the marginal likelihood $Z=\int L(\theta)\pi(\theta)\,d\theta$. For the two-parameter baryon-stopping model $(\rp,\omB)$ and the three-parameter quark-stopping model $(a_{11},\rp,\omB)$, the integral is computed by midpoint quadrature on grids of $400^2$ and $120^3$ points, respectively.
For the five-parameter crossover model, we use defensive importance sampling with $2\times10^6$ draws from a $0.7:0.3$ mixture of a fitted four-degree-of-freedom Student-$t$ distribution and the uniform prior; the effective sample size exceeds $3.3\times10^5$, and independent random seeds agree in $\ln Z$ to within $0.01$.

\subsection{Correlated observable uncertainties}
\label{sec:corr}

Since the cumulant ratios $\omega$, $S\sigma$, and $\kms$ at a given $\sNN$ are extracted from the same event sample, their statistical uncertainties are correlated. In heavy-ion fluctuation analyses, statistical error bars are routinely obtained from the classical multivariate delta method~\cite{Cramer1946,Serfling1980,Luo2012,Luo2013,Luo2015,Pandav2018,STAR2021,SiZhang2021}, which in principle also defines the off-diagonal covariance elements. Those off-diagonal terms are, however, omitted from published experimental tables, and subsequent phenomenological fits typically treat the published ratios as statistically independent even when drawing quantitative Bayesian conclusions (see, e.g., Ref.~\cite{Pihan2026}).

To overcome this limitation, we evaluate and incorporate the correlated uncertainties using a new practical framework while clarifying precisely how much of it is new relative to standard delta-method error propagation. At leading order in $1/N_{\rm ev}$, the underlying asymptotic estimator is identical to the classical delta theorem and is not claimed as a new statistical principle. What is new here is threefold: (i)~formulating the propagation directly on the empirical distribution $\hat P(N)$ via forward-mode automatic differentiation (AD), which eliminates observable-specific symbolic moment algebra and severe floating-point cancellation at high multiplicity; (ii)~closing the eighth-order moment hierarchy self-consistently from the physical CGF when raw event histograms are unavailable, so that the dimensionless correlation matrix is recovered without knowing the experimental event count $N_{\rm ev}$; and (iii)~embedding the resulting $3\times 3$ covariance matrices directly into MCMC parameter inference and Bayesian evidence integrals rather than retaining only diagonal error bars.

Specifically, let $\hat P(N)=n_N/N_{\rm ev}$ denote the empirical net-proton multiplicity distribution from $N_{\rm ev}$ independent collisions. Its bin counts follow the multinomial covariance
\begin{equation}
{\rm Cov}\big(\hat P(N),\hat P(M)\big)=\frac{1}{N_{\rm ev}}\left[\delta_{NM}P(N)-P(N)P(M)\right],
\label{eq:multinom}
\end{equation}
where $P(N)$ is the true multiplicity distribution and bin-to-bin correlations arise solely from unit normalization.
Evaluating the exact bin sensitivities $g_a(N)=\partial\mathcal O_a/\partial\hat P(N)$ of any functional $\mathcal O_a[\hat P]$ via forward-mode AD and exploiting the diagonal-minus-rank-one structure of Eq.~\eqref{eq:multinom} reduces the estimator covariance $\Sigma_{ab}$ to a single linear-time pass over the histogram support,
\begin{equation}
\Sigma_{ab}=\frac{1}{N_{\rm ev}}\!\left[\sum_{N}P(N)g_a(N)g_b(N)-\bar g_a\,\bar g_b\right],
\label{eq:adcov}
\end{equation}
with $\bar g_a=\sum_N P(N)g_a(N)$.
Unlike manual moment-Jacobian expansions---which proliferate combinatorially beyond fourth order and suffer from catastrophic cancellation when converting raw moments (kurtosis involves terms of order $\langle N\rangle^8$)---this histogram-AD formulation applies without modification to cumulant ratios, factorial cumulants, multidimensional $(p,\bar p)$ distributions, and linear efficiency-unfolding maps at microsecond cost, and is released in the open-source \textsc{CumulantCov} library~\cite{CumulantCov}.

For observables $(\omega,S\sigma,\kms)$ that depend on $P(N)$ only through raw moments $m_k=\sum_N N^k P(N)$ ($k\le 4$), Eq.~\eqref{eq:adcov} is algebraically equivalent at first order to the moment delta formula
\begin{equation}
\Sigma_{ab}=\frac{1}{N_{\rm ev}}\sum_{k,l=1}^{4}\frac{\partial\mathcal O_a}{\partial m_k}\left(m_{k+l}-m_k m_l\right)\frac{\partial\mathcal O_b}{\partial m_l},
\label{eq:sigmam}
\end{equation}
requiring moments up to $m_8$.
Because raw event-by-event histograms are not publicly archived across all BES-II energies, we close Eq.~\eqref{eq:sigmam} self-consistently using the eighth-order CGF expansion of Sec.~\ref{sec:model}, modeling the discrete pair-multiplicity distribution via the Conway--Maxwell--Poisson (CMP) family $P(\bar B=n)\propto \lambda_c^n/(n!)^{\nu_c}$~\cite{Conway1962,Shmueli2005}, with $(\lambda_c,\nu_c)$ matched to $(\langle\bar B\rangle,\omB)$ at each energy (spanning sub-Poissonian dispersion for $\nu_c>1$, Poisson at $\nu_c=1$, and super-Poissonian dispersion for $0\le\nu_c<1$).

To quantify cross-observable coupling independently of sample size, we form the dimensionless Pearson correlation matrix of the finite-sample estimators $\hat{\mathcal O}=(\hat\omega,\hat\kappa_3/\hat\kappa_2,\hat\kappa_4/\hat\kappa_2)$ across ensembles of $N_{\rm ev}$ collisions,
\begin{equation}
\rho_{ab}\equiv\rho(\mathcal O_a,\mathcal O_b)=\frac{\Sigma_{ab}}{\sqrt{\Sigma_{aa}\Sigma_{bb}}}\in[-1,1],
\label{eq:pearson}
\end{equation}
with $\rho_{aa}=1$.
Here $\rho_{ab}$ measures the statistical co-fluctuation of summary estimators evaluated on the same finite event sample rather than an intra-event multiparticle correlation. Because every $\Sigma_{ab}$ scales as $N_{\rm ev}^{-1}$, the unknown effective event count $N_{\rm ev}$ after centrality-bin-width weighting cancels identically in Eq.~\eqref{eq:pearson}.
Validating Eqs.~\eqref{eq:sigmam}--\eqref{eq:pearson} against $6000$ Monte Carlo pseudo-experiments of $N_{\rm ev}=2\times10^4$ events drawn from an explicit stopped-binomial plus thinned-CMP pair distribution confirms agreement within $\sim 1\%$ for standard deviations and within sampling noise for $\rho_{ab}$.

At each energy $i$, the $3\times3$ covariance matrix is assembled as $\Sigma^{(i)}=D_i\rho^{(i)}D_i$ with $D_i={\rm diag}(\sigma_{\omega,i},\sigma_{S\sigma,i},\sigma_{\kms,i}/\sqrt{\lambda})$, assuming total uncertainties share the statistical correlation structure at fixed $\sNN$ while distinct energies are independent:
\begin{equation}
\ln L(\theta)=-\frac{1}{2}\sum_{i=1}^{11} r_i^{T}\Sigma^{(i)\,-1}r_i,\quad r_i=d_i-m_i(\theta).
\label{eq:likecov}
\end{equation}
Evaluating $\rho^{(i)}$ at the baseline crossover median fixes a parameter-independent covariance; re-evaluating $\rho^{(i)}$ at the correlated-fit median shifts entries by $<0.001$, at the quark-stopping median by $<0.007$, and at pure baryon-stopping parameters by $<0.04$.

%% ------------------------------------------------------------------
\section{Results}
\label{sec:results}

\begin{figure}[!t]
\centering
\includegraphics[width=0.88\columnwidth]{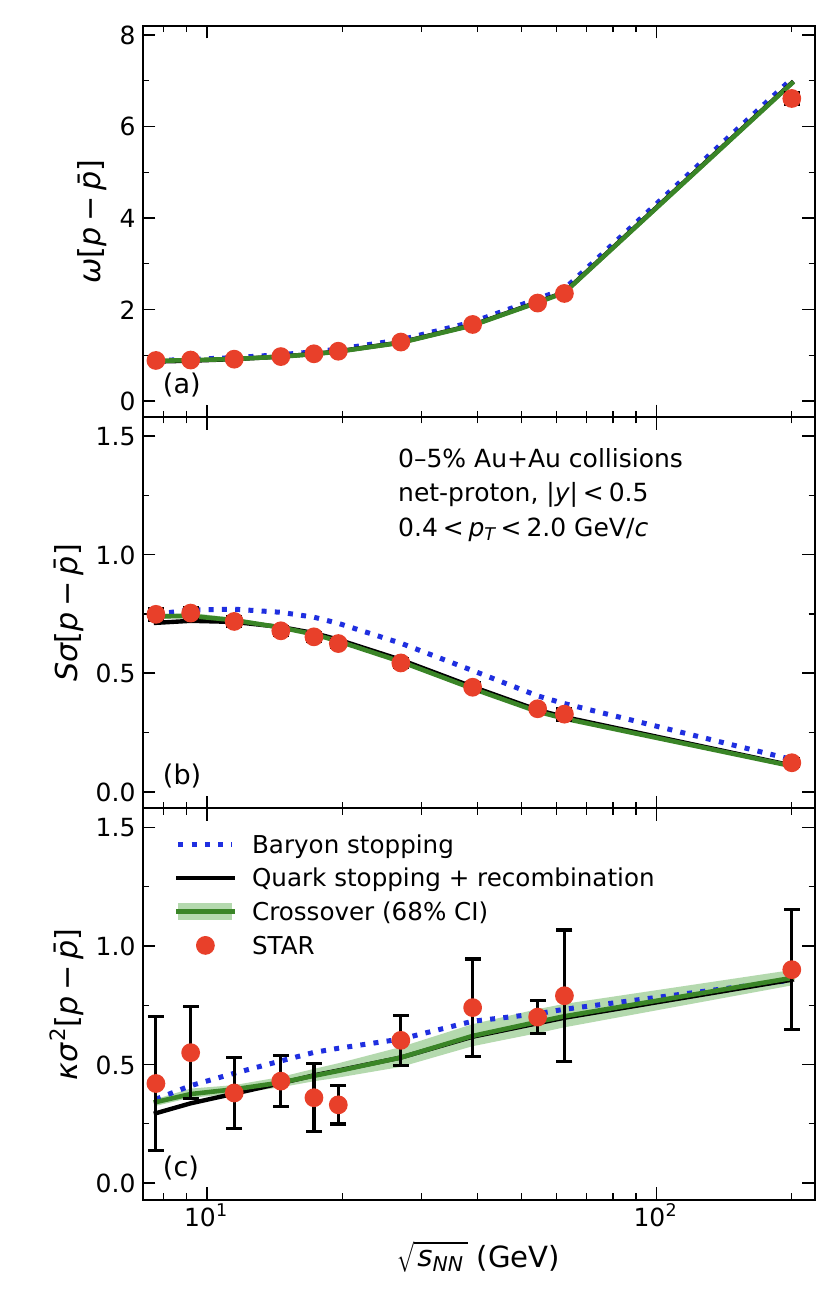}
\caption{Net-proton (a) scaled variance $\omega$, (b) skewness $S\sigma$, and (c) kurtosis $\kms$ versus collision energy $\sNN$ in 0--5\% Au+Au collisions. Curves show posterior predictive medians for pure baryon stopping (blue dotted), quark stopping with recombination (black solid), and the five-parameter crossover model (green solid, with shaded 68\% credible band) under flat priors and independent errors, with $\omB$ inferred in each case. Red circles show STAR data from Table~\ref{tab:data} including the $\epsilon=2\%$ uncertainty on $\omega$ and $S\sigma$.}
\label{fig:lines}
\end{figure}

Figure~\ref{fig:lines} compares the posterior predictive medians of all three models against the 33 STAR data points.
Even when $\omB$ is allowed to vary freely---driving $\omB\to 0.09^{+0.12}_{-0.07}$ to maximally suppress the pair kurtosis---pure baryon stopping systematically overpredicts both $S\sigma$ and $\kms$ above $10$\,GeV (predicting $S\sigma=0.71$ and $\kms=0.57$ at $19.6$\,GeV versus the measured $0.625\pm0.016$ and $0.33\pm0.08$, with $\chi^2_{\min}=177.9$).
By contrast, quark stopping with hadronic recombination and sub-Poissonian pair variance closely describes $\omega$, $S\sigma$, and the energy dependence of $\kms$ from $7.7$ to $200$\,GeV ($0.53$--$0.86$ across $27$--$200$\,GeV).
Two localized discrepancies remain: at $17.3$--$19.6$\,GeV the measured $\kms$ ($0.36\pm0.14$ and $0.33\pm0.08$) dips below the smooth crossover expectation ($0.45$ and $0.47$), and at $200$\,GeV all models exceed $\omega=6.61\pm0.14$ by $\sim 5\%$ ($6.94$--$7.04$), indicating stronger local pair correlation or annihilation at top RHIC energy than captured by an energy-independent $\rp$~\cite{STAR2021,Savchuk2021,Vovchenko2022,Savchuk2025}.

\begin{figure}[!t]
\centering
\includegraphics[width=0.49\textwidth]{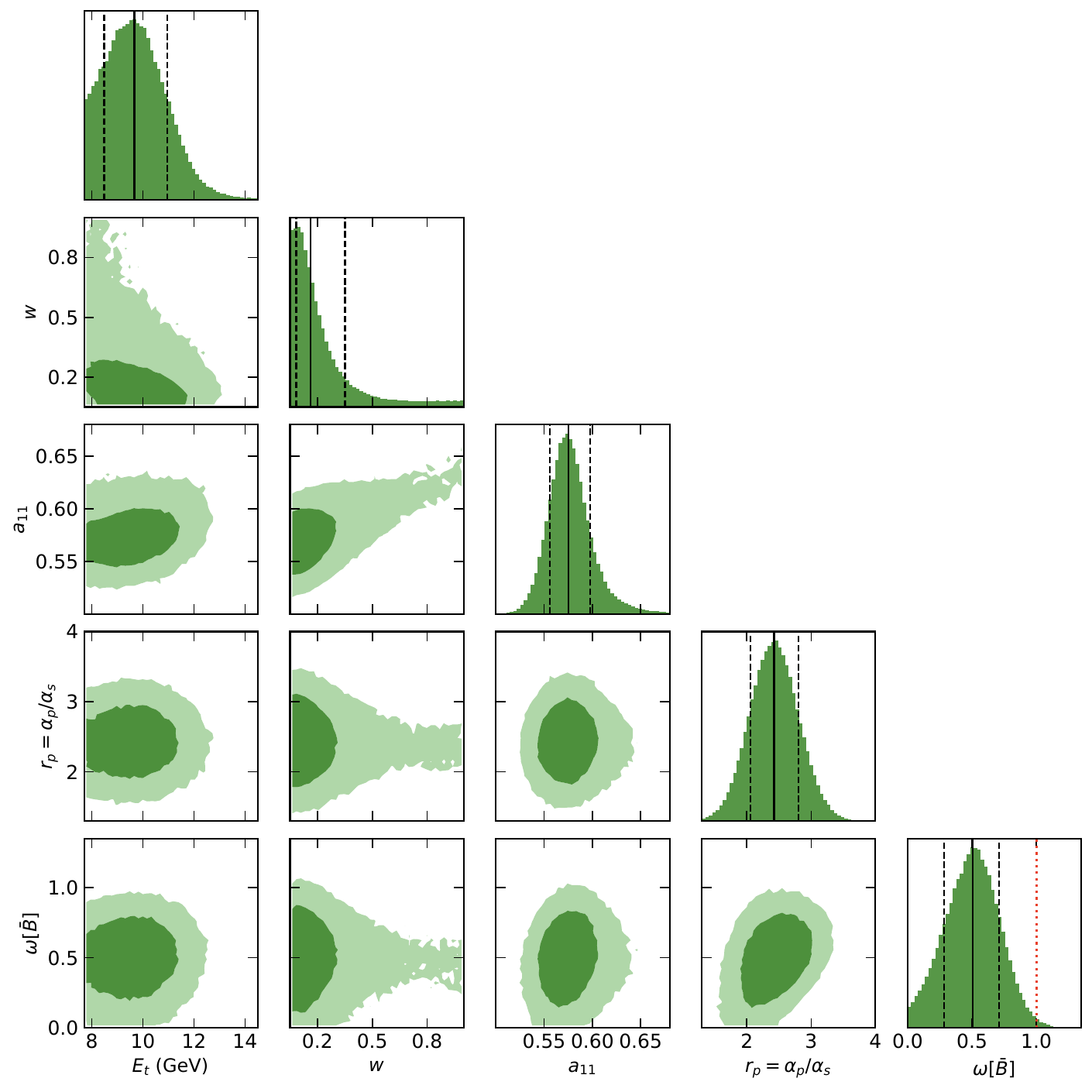}
\caption{Joint and marginal posteriors of the five-parameter crossover model $(\Et,w,a_{11},\rp,\omB)$ under flat priors (corresponding to $\pi(\Et)\propto 1/\Et$ in $\Et$) and independent errors. Solid and dashed black vertical lines mark posterior medians and 68\% credible intervals; the red dotted line in the $\omB$ panel marks the Poisson baseline $\omB=1$. Shaded contours enclose 68\% and 95\% posterior probability.}
\label{fig:corner}
\end{figure}

\begin{figure}[!t]
\centering
\includegraphics[width=\columnwidth]{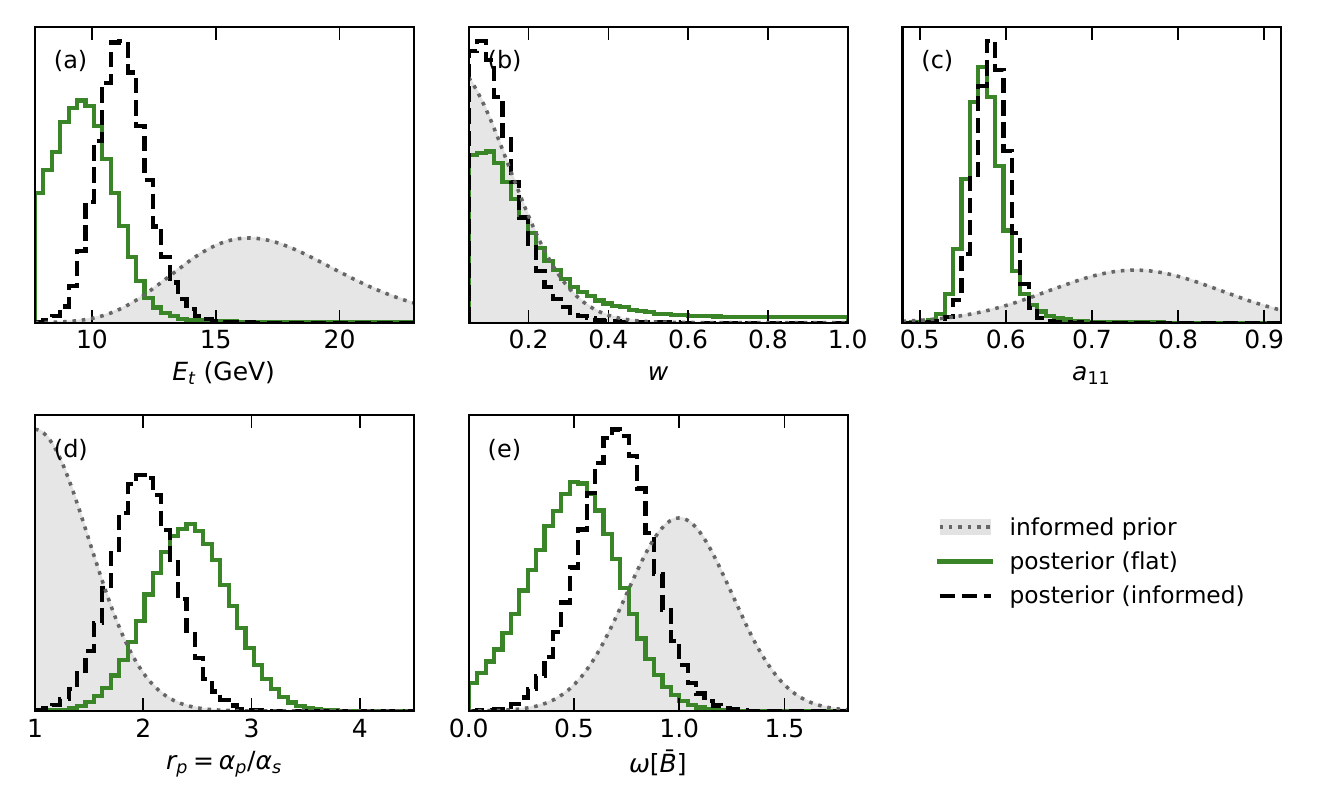}
\caption{Marginal posteriors of (a) $\Et$, (b) $w$, (c) $a_{11}$, (d) $\rp$, and (e) $\omB$ in the crossover model under flat priors (green solid) and informed priors (black dashed), compared with the analytical informed prior densities from Table~\ref{tab:priors} (gray shaded and dotted).}
\label{fig:prior}
\end{figure}

\begin{table}[t]
\centering
\footnotesize
\setlength{\tabcolsep}{3.3pt}
\caption{Posterior medians, 68\% credible intervals, and tail probabilities for the five-parameter crossover model ($\lambda=1$, $\epsilon=2\%$) under flat and informed priors, with independent and correlated observable errors.}
\label{tab:post}
\begin{tabular}{lcccc}
\toprule
 & \multicolumn{2}{c}{Flat priors} & \multicolumn{2}{c}{Informed priors}\\
Quantity & Indep. & Corr. & Indep. & Corr.\\
\midrule
$\Et$ (GeV) & $9.7^{+1.3}_{-1.2}$ & $9.6^{+1.5}_{-1.2}$ & $11.2^{+1.1}_{-1.0}$ & $11.3^{+1.2}_{-1.1}$\\
$\Et$ 95\% CI & $7.8$--$12.5$ & $7.8$--$14.0$ & $9.3$--$13.5$ & $9.2$--$14.0$\\
$\Et$ 95\% up. & $11.9$ & $12.6$ & $13.1$ & $13.5$\\
$P(\Et<15)$ & $99.4\%$ & $98.2\%$ & $99.9\%$ & $99.6\%$\\
$w$ & $0.16^{+0.18}_{-0.08}$ & $0.20^{+0.33}_{-0.11}$ & $0.12^{+0.07}_{-0.05}$ & $0.13^{+0.08}_{-0.05}$\\
$a_{11}$ & $0.575^{+0.022}_{-0.019}$ & $0.577^{+0.029}_{-0.022}$ & $0.584^{+0.018}_{-0.018}$ & $0.580^{+0.020}_{-0.019}$\\
$\rp$ & $2.43\pm0.38$ & $2.41\pm0.36$ & $2.00\pm0.30$ & $2.06\pm0.28$\\
$\omB$ & $0.50^{+0.21}_{-0.22}$ & $0.50^{+0.20}_{-0.22}$ & $0.70\pm0.17$ & $0.66\pm0.17$\\
$\omB$ 95\% CI & $0.09$--$0.90$ & $0.09$--$0.89$ & $0.36$--$1.04$ & $0.33$--$0.98$\\
$P(\omB<1)$ & $99.2\%$ & $99.5\%$ & $96.3\%$ & $98.0\%$\\
$\chi^2_{\min}$ (33) & $14.7$ & $14.8$ & $18.7$ & $18.8$\\
\bottomrule
\end{tabular}
\end{table}

Figures~\ref{fig:corner} and~\ref{fig:prior} and Table~\ref{tab:post} present the inferred parameter constraints for the crossover model.
Inferring $\omB$ leaves the low-energy crossover constraint virtually unchanged relative to fixed-pair-variance treatments: under flat priors and independent errors, $\Et=9.7^{+1.3}_{-1.2}$\,GeV with $P(\Et<15\,\text{GeV})=99.4\%$ and $P(\Et>20\,\text{GeV})=0.2\%$.
Even under the informed prior centered at $17$\,GeV, the data pull the posterior down to $\Et=11.2^{+1.1}_{-1.0}$\,GeV [Fig.~\ref{fig:prior}(a)], excluding a baryon-to-quark stopping transition in the $14$--$20$\,GeV region.
Meanwhile, the flat-prior posterior retains finite density down to the $7.7$\,GeV boundary with $P(\Et<9.2\,\text{GeV})=35\%$: quark stopping must already dominate by $\sNN\simeq 11.5$\,GeV, where pure baryon stopping overshoots $S\sigma$ ($0.770$ versus $0.718\pm0.021$), leaving at most the $7.7$ and $9.2$\,GeV points in a predominantly hadronic stopping regime.
The width $w=0.16^{+0.18}_{-0.08}$ favors a rapid transition with an upper tail correlated with $a_{11}$ ($\rho=0.62$), whereas the hadron mobility is tightly constrained to $a_{11}=0.575^{+0.022}_{-0.019}$ ($0.584\pm0.018$ under informed priors), substantially below the value $a_{11}=0.75$ assumed in Ref.~\cite{Savchuk2025}. Although this smaller value of $a_{11}$ yields a somewhat larger kurtosis, it provides a much better description of the skewness, which dominates the likelihood owing to its smaller uncertainties.

A central new result of the five-parameter inference is the constraint on the produced-pair scaled variance $\omB$.
Under flat priors, the crossover fit yields $\omB=0.50^{+0.21}_{-0.22}$ (95\% credible interval $0.09$--$0.90$), disfavoring uncorrelated Poisson pair creation ($\omB=1$) with posterior probability $P(\omB<1)=99.2\%$ and lowering $\chi^2_{\min}$ from $20.5$ (at fixed $\omB=1$) to $14.7$ ($\Delta\chi^2_{\min}=5.8$).
Essentially the same sub-Poissonian value is obtained in the three-parameter quark-stopping model ($\omB=0.45^{+0.21}_{-0.22}$, $P(\omB<1)=99.6\%$), while the informed prior centered at $\omB=1.0$ is pulled downward to $\omB=0.70\pm0.17$ [$0.66\pm0.17$ with correlated errors; Fig.~\ref{fig:prior}(e)].
Remarkably, the inferred median $\omB\simeq 0.50$ coincides with the asymptotic canonical exact-conservation limit $\omB\to 1/2$ of the Bessel distribution at high pair multiplicity~\cite{Begun2004,BMRS2021} and is also compatible with additional variance suppression from hadronic $B\bar B$ annihilation~\cite{Savchuk2021}, whereas super-Poissonian pair fluctuations ($\omB>1$) are strongly excluded.
As seen in Fig.~\ref{fig:corner}, $\omB$ exhibits a moderate positive correlation with $\rp=2.43\pm0.38$ ($\rho=0.33$ independent, $0.41$ correlated), because larger $\rp$ increases $\alpha_p$ and amplifies the negative $(\omB-1)$ contribution in Eq.~\eqref{eq:pairs}, while $\omB$ is nearly uncorrelated with $\Et$ ($\rho=0.01$), $w$ ($-0.05$), and $a_{11}$ ($0.11$).

\begin{figure}[!t]
\centering
\includegraphics[width=\columnwidth]{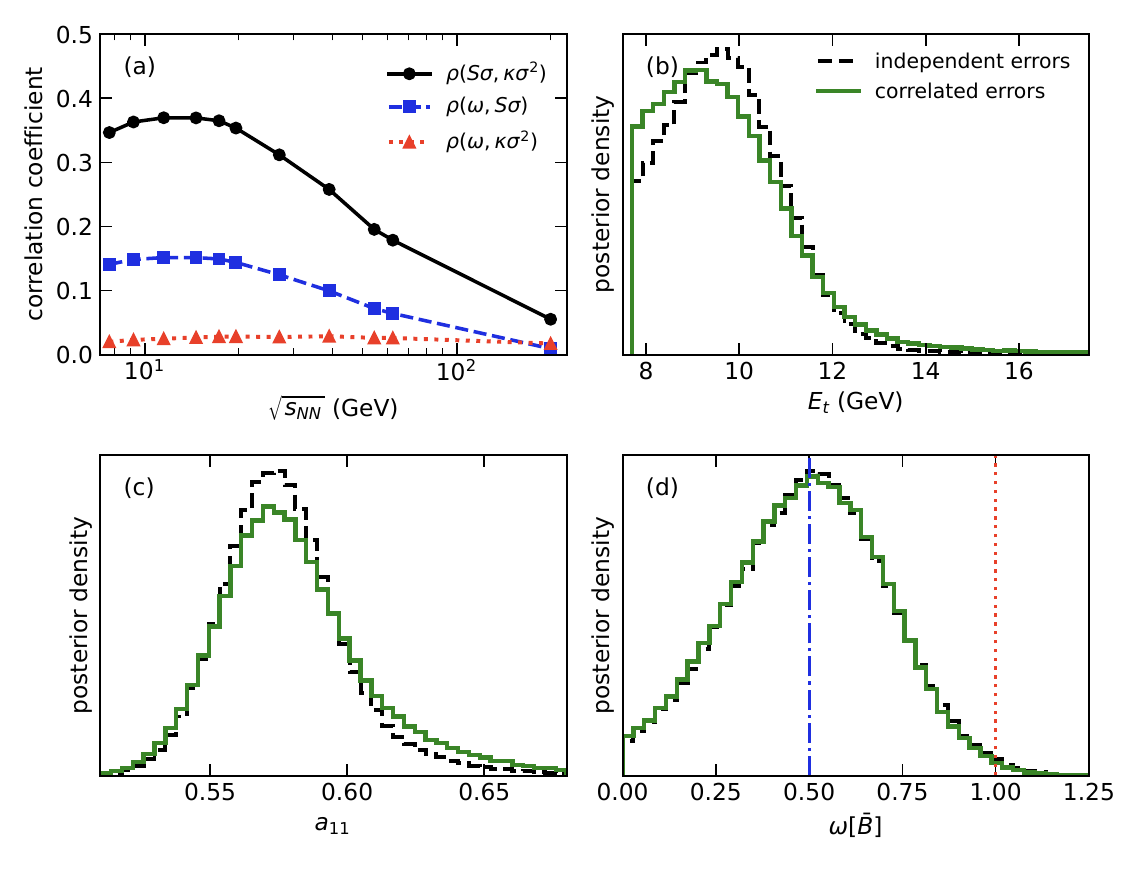}
\caption{(a) Estimator Pearson correlation coefficients $\rho(\mathcal O_a,\mathcal O_b)$ [Eq.~\eqref{eq:pearson}] among $(\omega,S\sigma,\kms)$ versus $\sNN$ from eighth-order multinomial moment propagation evaluated at the baseline crossover median. Marginal posteriors of (b) $\Et$, (c) $a_{11}$, and (d) $\omB$ under flat priors with independent (black dashed) and correlated (green solid) observable uncertainties; vertical lines in panel (d) indicate the asymptotic canonical limit ($\omB=1/2$, blue dash-dotted) and Poisson pair production ($\omB=1$, red dotted).}
\label{fig:corr}
\end{figure}

\begin{table}[t]
\centering
\footnotesize
\setlength{\tabcolsep}{2.8pt}
\caption{Bayesian model comparison under flat priors ($\lambda=1$, $\epsilon=2\%$) for independent and correlated observable errors, with $\omB$ inferred in all three models. Here $\ln B$ denotes the log Bayes factor relative to pure baryon stopping.}
\label{tab:evidence}
\begin{tabular}{lcccccc}
\toprule
 & \multicolumn{3}{c}{Independent} & \multicolumn{3}{c}{Correlated}\\
Model & $\chi^2_{\min}$ & $\ln Z$ & $\ln B$ & $\chi^2_{\min}$ & $\ln Z$ & $\ln B$\\
\midrule
Baryon ($\rp,\omB$) & $177.9$ & $-93.3$ & $0$ & $158.4$ & $-82.2$ & $0$\\
Quark ($a_{11},\rp,\omB$) & $23.4$ & $-17.4$ & $+75.9$ & $21.3$ & $-16.4$ & $+65.9$\\
Cross.\ ($\theta$) & $14.7$ & $-17.1$ & $+76.2$ & $14.8$ & $-16.7$ & $+65.5$\\
\bottomrule
\end{tabular}
\end{table}

Figure~\ref{fig:corr}(a) shows the estimator Pearson correlation coefficients $\rho_{ab}(\sNN)$ obtained from Eqs.~\eqref{eq:sigmam}--\eqref{eq:pearson}.
Their collision-energy dependence reflects the skewness of the net-proton distribution: below $20$\,GeV, stopped baryons make $P(N)$ strongly right-skewed ($S\sigma\approx 0.63$--$0.75$), so upward tail fluctuations in a finite event sample simultaneously raise both $\hat\kappa_3/\hat\kappa_2$ and $\hat\kappa_4/\hat\kappa_2$, yielding $\rho(S\sigma,\kms)\approx 0.35$--$0.37$ and $\rho(\omega,S\sigma)\approx 0.14$--$0.15$.
Toward $200$\,GeV, symmetric pair production dominates ($S\sigma\to 0.12$) and odd central moments become small, decoupling odd-order from even-order estimators ($\rho(S\sigma,\kms)=0.06$ and $\rho(\omega,S\sigma)=0.01$ at $200$\,GeV), while subtracting $3\hat\kappa_2^2$ and normalizing by $\hat\kappa_2$ in $\hat\kappa_4/\hat\kappa_2$ keeps $\rho(\omega,\kms)\le 0.03$ across all energies.
Incorporating the full $3\times3$ covariance shifts every posterior median by less than $0.15\sigma$ [Table~\ref{tab:post} and Figs.~\ref{fig:corr}(b--d)]---in particular leaving $\omB=0.50^{+0.20}_{-0.22}$ virtually unchanged---while widening the credible intervals of $a_{11}$ by $\sim 25\%$ and the upper tail of $w$ by $\sim 75\%$.

Table~\ref{tab:evidence} summarizes the Bayesian model comparison when $\omB$ is inferred on equal footing across all three models.
Pure baryon stopping remains decisively excluded ($\ln B\approx 76$ for independent errors and $\ln B\approx 66$ for correlated errors).
Comparing the five-parameter crossover model directly against three-parameter quark stopping with recombination gives $\ln B_{\text{cross/quark}}=+0.32$ for independent errors ($+0.27$ without $200$\,GeV) and $-0.38$ for correlated errors ($-0.44$ without $200$\,GeV). This illustrates a subtle threshold effect in which the nominal preference between the two models reverses when observable correlations are included, although the statistical significance in either case remains weak.
The Occam penalty of introducing $(\Et,w)$ nearly balances the $\Delta\chi^2_{\min}\approx 6.5$--$8.7$ improvement coming from the $7.7$ and $9.2$\,GeV points: the data decisively require quark stopping with hadronic recombination and sub-Poissonian pair variance, but do not statistically favor a crossover within the BES energy range over quark stopping down to $7.7$\,GeV.

\begin{table}[t]
\centering
\footnotesize
\setlength{\tabcolsep}{2.9pt}
\caption{Sensitivity of the crossover posterior (medians and 68\% intervals; flat priors, independent errors) to the kurtosis weight $\lambda$, removal of the $200$\,GeV point, and the relative uncertainty $\epsilon$ added to $\omega$ and $S\sigma$.}
\label{tab:robust}
\begin{tabular}{lccccc}
\toprule
Variation & $\Et$ (GeV) & $a_{11}$ & $\rp$ & $\omB$ & $\chi^2_{\min}$\\
\midrule
$\lambda=0.5$ & $9.6^{+1.3}_{-1.2}$ & $0.575^{+0.024}_{-0.020}$ & $2.44\pm0.38$ & $0.52^{+0.28}_{-0.27}$ & $12.2$\\
$\lambda=1$, $\epsilon=2\%$ & $9.7^{+1.3}_{-1.2}$ & $0.575^{+0.022}_{-0.019}$ & $2.43\pm0.38$ & $0.50^{+0.21}_{-0.22}$ & $14.7$\\
$\lambda=2$ & $9.8^{+1.2}_{-1.2}$ & $0.576^{+0.020}_{-0.019}$ & $2.42\pm0.38$ & $0.51^{+0.16}_{-0.18}$ & $19.8$\\
$\lambda=4$ & $10.0^{+1.0}_{-1.1}$ & $0.579^{+0.018}_{-0.018}$ & $2.42\pm0.39$ & $0.52^{+0.12}_{-0.15}$ & $29.6$\\
No $200$\,GeV & $9.7^{+1.3}_{-1.2}$ & $0.575^{+0.024}_{-0.020}$ & $2.19\pm0.38$ & $0.45^{+0.23}_{-0.23}$ & $8.0$\\
$\epsilon=1\%$ & $9.7^{+0.9}_{-0.9}$ & $0.570^{+0.015}_{-0.014}$ & $2.46\pm0.23$ & $0.51^{+0.20}_{-0.20}$ & $31.5$\\
$\epsilon=5\%$ & $10.1^{+2.7}_{-1.7}$ & $0.586^{+0.044}_{-0.038}$ & $2.43^{+0.82}_{-0.69}$ & $0.49^{+0.23}_{-0.27}$ & $7.7$\\
$\epsilon=0$ & $9.6^{+0.4}_{-0.4}$ & $0.551\pm0.010$ & $2.62\pm0.15$ & $0.50\pm0.19$ & $103.0$\\
\bottomrule
\end{tabular}
\end{table}

Table~\ref{tab:robust} demonstrates the stability of all inferred parameters under systematic variations of the likelihood. Because the smaller uncertainties of $\omega$ and $S\sigma$ outweigh $\kms$ in the baseline fit, we introduce the weight $\lambda$ to test the impact of increasing the statistical weight of the kurtosis.
Varying $\lambda\in[0.5,4]$ changes the medians of $\Et$, $a_{11}$, $\rp$, and $\omB$ by at most $0.4$\,GeV, $0.004$, $0.02$, and $0.02$, respectively (and by $\le 0.13$\,GeV for $\Et$ in the correlated likelihood), while tightening the 68\% interval on $\omB$ from $\pm0.27$ at $\lambda=0.5$ to $\pm0.14$ at $\lambda=4$ because $\omB$ enters directly through $\kappa_4^{\rm pair}$. This stability confirms that skewness is the primary observable driving the preference for quark stopping. As shown in Ref.~\cite{Savchuk2025}, weaker hadronic diffusion can reproduce the $\kms$ minimum at $\sNN=17.3$--$19.6$\,GeV, but such values of $a_{11}$ are disfavored here by the simultaneous fit to $S\sigma$ and $\omega$.
Removing the $200$\,GeV point leaves $\Et$ and $a_{11}$ unchanged, shifts $\rp$ to $2.19\pm0.38$ and $\omB$ to $0.45\pm0.23$, and reduces $\chi^2_{\min}$ to $8.0$ across the 30 data points from $7.7$ to $62.4$\,GeV.
Varying $\epsilon$ from $0$ to $5\%$ keeps the median of $\omB$ within $0.49$--$0.51$ with $P(\omB<1)>99\%$ throughout, and preserves $\Et\lesssim 10.1$\,GeV in every case.

%% ------------------------------------------------------------------
\section{Discussion and Conclusions}
\label{sec:conc}

A joint five-parameter Bayesian analysis of STAR net-proton fluctuations across $\sNN=7.7$--$200$\,GeV establishes three principal conclusions:
(i)~Stopping of intact baryons alone is incompatible with the measured skewness and kurtosis even when pair-multiplicity fluctuations are varied freely ($\ln B\approx 66$--$76$), whereas quark stopping followed by hadronization and partial rapidity diffusion ($a_{11}=0.58\pm0.02$) captures the global energy evolution of $(\omega,S\sigma,\kms)$. Non-critical stopping dynamics must therefore be treated alongside freeze-out thermodynamics when extracting baryon susceptibilities or searching for critical signatures~\cite{Pihan2026}.
(ii)~Promoting the produced-pair scaled variance $\omB$ to an inferred parameter reveals strong empirical evidence for sub-Poissonian pair fluctuations, $\omB=0.50^{+0.21}_{-0.22}$ ($P(\omB<1)>99\%$). This value agrees naturally with exact global baryon conservation in the canonical ensemble ($\omB\to 1/2$)~\cite{Begun2004,BMRS2021} and hadronic $B\bar B$ annihilation~\cite{Savchuk2021}, while ruling out large super-Poissonian pair-number fluctuations and disfavoring uncorrelated Poisson pair creation.
(iii)~Contrary to qualitative estimates placing a baryon-to-quark stopping transition near $14$--$20$\,GeV~\cite{Savchuk2025}, the joint fit restricts any crossover to $\Et<12.6$\,GeV (95\% upper bound) and finds no statistical preference for a crossover within the collider BES range over quark stopping down to $7.7$\,GeV ($\ln B$ between $+0.3$ and $-0.4$).
Testing for an onset of quark stopping thus motivates precision cumulant measurements in the fixed-target regime below $7.7$\,GeV.

Several simplifying approximations qualify these results: our baseline uses a two-window phase-space partition with collision-energy-independent $a_{11}$, $\rp$, and effective $\omB$, fixed $B_s=338$ and $q=0.4$, and a logistic crossover profile~\eqref{eq:cross}; $\omega$ and $S\sigma$ include an assigned $\epsilon=2\%$ multiplicity/model uncertainty; and total uncertainties at each energy are assumed to follow the multinomial statistical correlation matrix with zero covariance across distinct beam energies.
Allowing $\omB$ and $\rp$ to evolve self-consistently with collision energy and extending the stopped-quark inference to fifth- and sixth-order proton factorial cumulants~\cite{STAR2025,STAR2026} across rapidity acceptance cuts provide natural directions for future work.

\section*{Data and code availability}
The experimental data analyzed here are publicly available from the HEPData records accompanying Refs.~\cite{STAR2021,STAR2025}, and the general multinomial cumulant-covariance framework is available in \textsc{CumulantCov}~\cite{CumulantCov}.
All Python scripts, MCMC chains, covariance matrices, BibTeX database, and evidence calculations that reproduce the tables and figures of this Letter are included in the accompanying analysis package.

\section*{Declaration of generative AI and AI-assisted technologies in the writing process}
During the preparation of this work, the authors used Anthropic Claude and Google Antigravity to assist with code verification, literature cross-checking, and manuscript editing. After using these tools, the authors reviewed and verified all calculations, figures, and text and take full responsibility for the content of the publication.

\bibliographystyle{elsarticle-num}
\bibliography{references}

\end{document}